\documentclass[twocolumn]{aastex701}
\usepackage{amsmath}
\usepackage{booktabs}
\shorttitle{Bright Self-Lensing Binaries}
\shortauthors{Kawahara et al.}
\newcommand{\Msun}{M_{\odot}}
\newcommand{\Rsun}{R_{\odot}}
\newcommand{\Twd}{T_{\rm WD}}
\newcommand{\Mwd}{M_{\rm WD}}
\newcommand{\gaia}{\textit{Gaia}}
\defcitealias{2018AJ....155..144K}{K18}
\begin{document}

\title{The Brightest Self-Lensing Binaries Identified with \gaia\ DR4 and TESS}

\author[0000-0003-3309-9134]{Hajime Kawahara}
\email{kawahara@ir.isas.jaxa.jp}
\affiliation{Department of Space Astronomy and Astrophysics, ISAS/JAXA, 3-1-1, Yoshinodai, Sagamihara, Kanagawa, 252-5210 Japan}
\affiliation{Department of Astronomy, Graduate School of Science, The University of Tokyo, 7-3-1 Hongo, Bunkyo-ku, Tokyo 113-0033, Japan}

\author[0000-0003-1579-5937]{Takato Tokuno}
\email{takato.astron@gmail.com}
\affiliation{Department of Earth and Space Science, Graduate School of Science, The University of Osaka, 1-1 Machikaneyama, Toyonaka, Osaka 560-0043, Japan}

\author[0000-0003-1298-9699]{Kento Masuda}
\email{kmasuda@ess.sci.osaka-u.ac.jp}
\affiliation{Department of Earth and Space Science, Graduate School of Science, The University of Osaka, 1-1 Machikaneyama, Toyonaka, Osaka 560-0043, Japan}

\author[0000-0002-8461-5517]{Ataru Tanikawa}
\email{tanik@g.fpu.ac.jp}
\affiliation{Center for Information Science, Fukui Prefectural University, 4-1-1 Kenjojima, Matsuoka, Eiheiji-cho, Fukui 910-1142, Japan}

\begin{abstract}
We report the identification and characterization of two self-lensing binaries (SLBs) using \textit{Gaia} Data Release 4 (DR4) and TESS. We searched the TESS light curves of 14,344 binary candidates selected from \textit{Gaia} DR4 and identified two SLBs, TIC 272090787 (SLB5) and TIC 382044802 (SLB6), each consisting of a white dwarf (WD) and a main-sequence star, with nearly circular orbits and periods of 79.6 and 21.7 days, respectively. A centroid analysis of the TESS time-series images reveals no evidence that the self-lensing pulses originate from nearby sources. We also find evidence for secondary eclipses near orbital phase 0.5 in both systems. By jointly fitting the self-lensing pulses, secondary eclipses, epoch radial velocities, and astrometric positions, we constrain the system parameters and infer WD masses and effective temperatures of $0.637^{+0.047}_{-0.046}\,M_\odot$ and $8700^{+1100}_{-900}$ K for SLB5, and $1.04^{+0.064}_{-0.066}\,M_\odot$ and $12700^{+3900}_{-2300}$ K for SLB6. Both WDs have cooling ages of approximately 1 Gyr. For SLB6, we find orbital modulation consistent with Doppler beaming induced by the orbital motion of the luminous star. Both systems likely underwent common-envelope evolution. The lack of significant barium enrichment in SLB6 is consistent with an intermediate-mass asymptotic giant branch progenitor. Both systems could form carbon--oxygen plus helium double-WD binaries if they survive a second common-envelope phase.
SLB5 and SLB6 are approximately 20 and 40 times brighter, respectively, than a typical SLB discovered by \textit{Kepler}, making them particularly favorable targets for detailed follow-up observations.

\end{abstract}




\section{Introduction}

When a compact object passes in front of its stellar companion, gravitational lensing magnifies the light of the companion.
Such systems, known as self-lensing binaries (SLBs), were theoretically predicted about 60 years ago \citep{1969ApJ...156.1013T, Leibovitz1971,Maeder1973} and have since been identified and characterized using \textit{Kepler} light curves (\citealp{Kruse2014}; \citealp{2018AJ....155..144K}, hereafter K18; \citealp{Masuda2019,Yamaguchi2024Triple}).
The compact object in an SLB can be a white dwarf (WD), a neutron star, or a black hole; however, all known SLBs contain a WD and a main-sequence (MS) star.

WD--MS binaries that produce net self-lensing brightenings generally have relatively long orbital periods, from tens to thousands of days, because the lensing magnification must exceed the flux blocked by the WD. 
Large samples of long-period WD--MS binaries have recently been identified with \textit{Gaia} \citep{Shahaf2024}.
About 1\% of solar-type stars are estimated to have WD companions with orbital periods of 100--1000 days \citep{Masuda2019,Yamaguchi2024TESS}.
Proposed formation channels include stable mass transfer (e.g., \citetalias{2018AJ....155..144K}; \citealp{2026ApJ..1009...74Z}) and common-envelope (CE) evolution \citep[e.g.,][]{Belloni2024,Yamaguchi2024Formation,2026arXiv261113502S}.
{Measurements of WD masses and orbital periods constrain envelope removal and orbital evolution, providing tests of these formation channels.}

The five SLBs discovered in \textit{Kepler} photometry are relatively faint, with \textit{Kepler}-band magnitudes of $Kp\simeq13.1$--14.7 (\citealp{Kruse2014}; \citetalias{2018AJ....155..144K}; \citealp{Masuda2019}).
{Brighter SLBs facilitate measurements of the luminous stars' atmospheric parameters and chemical abundances, providing additional constraints on their evolutionary histories.}
Searches of TESS light curves have reported additional SLB candidates requiring further confirmation \citep{Yamaguchi2024TESS}.
TESS self-lensing pulses have also been detected from the previously known system KIC~12254688 \citep{Sorabella2024}.
For long-period systems, individual TESS sectors often contain at most one self-lensing pulse, making periodicity difficult to establish \citep{Yamaguchi2024TESS}. Orbital solutions from \gaia\ can guide target selection and allow candidate pulses to be compared with predicted conjunction times. 

In this Letter, we identify and characterize two bright SLBs through a \gaia\ DR4-selected search of TESS photometry. 
{Sections~2 and~\ref{sec:system-parameters} describe the search and joint photometric, radial-velocity, and astrometric analysis; Sections~4 and~5 discuss the evolutionary implications and summarize our findings.}

\section{Identification and Confirmation}

\begin{figure*}[!t]
\centering
\includegraphics[width=\textwidth]{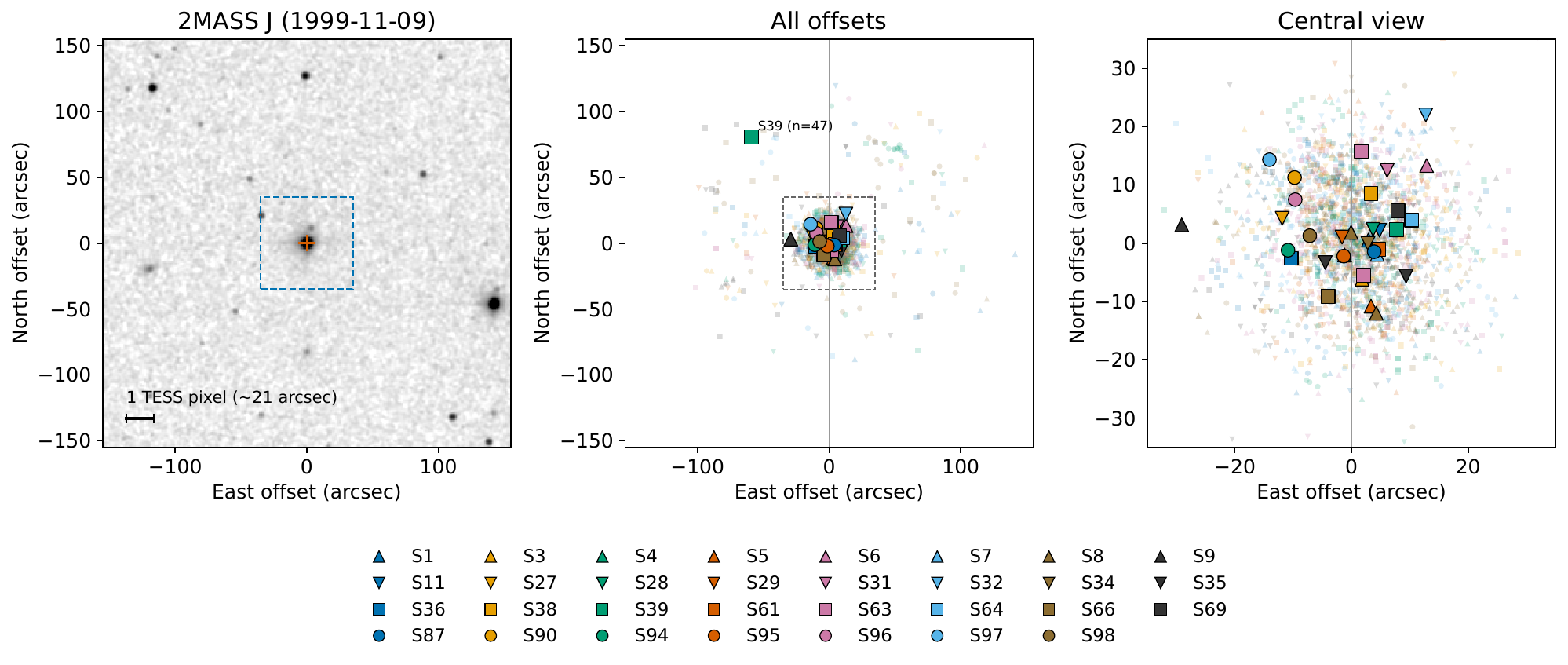}
\caption{Archival imaging and difference-image centroid offsets for TIC~382044802.
\textit{Left:} Observed $J$-band images from the \href{https://doi.org/10.26131/IRSA121}{2MASS All-Sky Atlas}. The field spans $310\times310$~arcsec, matching the middle panel, with north up and east to the right. The horizontal scale bar represents the apparent size of a TESS pixel ($\simeq21$~arcsec).
The dashed squares in the left and middle panels mark the $70\times70$~arcsec region enlarged on the right.
\textit{Middle and right:} Centroid offsets following \citetalias{2018AJ....155..144K}.
Large outlined symbols show 35 individual pulses in 31 TESS sectors, relative to the pixel response function (PRF) centroid of each pulse-masked sector-mean image. Faint dots show 67 artificial pulses per event, injected in the same sector. The scatter of these artificial pulses provides an empirical localization diagnostic of the centroid shift \citepalias{2018AJ....155..144K}.
Only events with incomplete in-pulse or adjacent out-of-pulse windows were excluded. }
\label{fig:tic382044802-pixels}
\end{figure*}

We assessed 14,547 distinct sources with astrometric or spectroscopic binary solutions selected from the \textit{Gaia} DR4 catalogue \citep{GaiaDR4NSS} and searched usable TESS photometry for 14,344 of them across the two selections described below; 203 sources had no usable photometry.

We selected SLB candidates from the main and supplementary \gaia\ DR4 non-single-star catalogues, requiring orbital \texttt{significance}$>10$, \texttt{gof}$<5$, and $\varpi/\sigma_\varpi>10$ with positive parallax\footnote{Here \texttt{gof} denotes goodness of fit, and $\varpi$ and $\sigma_\varpi$ are the parallax and its standard uncertainty, respectively.}.

Selection 1 targets typical-mass WD companions. We selected \texttt{Orbital} or \texttt{AstroSpectroSB1} solutions with $G<13$, $50\leq P/{\rm d}\leq1000$, $80^\circ\leq i\leq100^\circ$, and $\sigma_i<5^\circ$. Selection 2 targets massive WD, neutron-star, and black-hole companions. We adopted broader criteria of $G<13$, $0.5\leq P/{\rm d}<3000$, $70^\circ<i<110^\circ$, and $\sigma_i<10^\circ$, also including \texttt{SB1} solutions with mass functions $f(M)>0.15\,\Msun$ and assuming isotropic inclinations.

Selection 1 contributes 10,853 sources with usable TESS photometry and Selection 2 adds 3,491, giving 14,344 searched sources in total. We applied primary mass and radius constraints based on FLAME\footnote{FLAME (Final Luminosity Age Mass Estimator) is the \gaia\ pipeline that estimates stellar luminosities, radii, masses, and ages from atmospheric parameters, photometry, astrometry, and stellar-evolution models \citep{Creevey2026FLAME}.} estimates.

Assuming negligible companion light, we retained systems whose sampled orbital parameters yielded eclipsing configurations with positive net lensing amplification and companion masses of $0.3$--$1.4\,\Msun$ for Selection 1 or $1.2$--$100\,\Msun$ for Selection 2. For the $12\leq G<13$ subset of Selection 1 and for Selection 2, we required catalogue $\log g\geq3.5$ (cgs), used as a dwarf/subgiant proxy.

We associated the selected \gaia\ sources with the TESS Input Catalog (TIC) using a unique matching \gaia\ identifier where available. Otherwise, we required a unique positional match within $1$~arcsec after propagating the TIC proper motions from J2000 to J2017.5, together with a $G$-magnitude difference $\Delta G<0.75$~mag. We attempted to search all available TESS sectors, supplementing available light curves with TESScut aperture photometry where necessary.

We searched for positive pulses and compared their timing with the conjunctions predicted by the \textit{Gaia} orbital solutions.
This search was performed automatically using GPT-6.2 Astra. 
We vetted candidates by combining automated screening with detailed inspection of high-priority events, including checks of local baselines, uncorrected photometry, and images where available.
We identified repeating brightenings with periods of 79.6 and 21.7 days in TIC~272090787 (\textit{Gaia} source 5213080743808714112) and TIC~382044802 (\textit{Gaia} source 4763604543604790272), selected through Selections 1 and 2, respectively.

TIC~272090787 and TIC~382044802 have \gaia\ magnitudes of $G=10.54$ and $9.91$, respectively (Table~\ref{tab:tic382044802-joint-fit}), whereas the five previously confirmed \textit{Kepler} SLBs have $G\gtrsim13$ \citep{GaiaDR4Source,Yamaguchi2024TESS}. They are thus the two optically brightest known SLBs, with $G$-band fluxes approximately 20 and 40 times the median of the \textit{Kepler} sample.

After independently identifying TIC~272090787, we found a Zenodo entry by Gary Aryg \citep{Aryg2026}. The archive, published on 2026 November 24, reports TIC~272090787 as a new SLB based on \textit{Gaia} DR3 (not DR4) and TESS data. 
Therefore we do not claim the first identification of TIC~272090787. In this Letter, we characterize both systems through joint modeling of the TESS photometry and \textit{Gaia} DR4 epoch radial velocities (RVs) and astrometry. We present the supporting analyses, including the pixel-level validation, in greater detail for TIC~382044802. Because TIC~272090787 was reported first, we hereafter refer to it as SLB5 and to TIC~382044802 as SLB6.

The centroid shift during pulse events provides a diagnostic of contamination from nearby sources. Following \citetalias{2018AJ....155..144K}, we fitted pixel response functions (PRFs) to individual in-minus-out pulse images and compared their centroids with those of the sector-mean images after pulse masking.
For each event, we assessed the localization scatter using 67 artificial pulses injected at other times in the same sector. Figure~\ref{fig:tic382044802-pixels} shows the results of the centroid shift analysis for SLB6.
Most offsets cluster near the target; the event in Sector~39 has the largest centroid offset ($99.9$~arcsec). However, offsets at least this level occur in 28 of the 2345 artificial pulses ($ \sim 1.2\% $), compared with one of the 35 observed pulses ($\sim 2.9\%$). The Sector~39 event is therefore compatible with the tail of the empirical localization scatter. This analysis yielded no evidence that the observed pulses originated from nearby stars rather than the target itself. We likewise found no evidence of contamination by nearby stars for SLB5.

For SLB6, a photospheric fit to the optical and 2MASS photometry predicts WISE fluxes consistent with no significant infrared excess: the W3 and W4 residuals are $+0.44\sigma$ and $+2.07\sigma$, respectively.
We find no secure radio counterpart in RACS at 887.5 and 1367.5~MHz \citep{Hale2021RACS,Duchesne2024RACS} or SUMSS at 843~MHz \citep{Mauch2003SUMSS}, and no positional match in the ATNF pulsar catalogue \citep[version 2.9.0;][]{Manchester2005ATNF}.

We also retrieved 31 epoch RVs and 681 along-scan CCD position measurements from \textit{Gaia} DR4 for joint modeling of the orbital parameters. The simultaneous fit to the primary and secondary photometry, epoch RVs, and epoch astrometry is presented in Section~\ref{sec:system-parameters}.

\section{The System Parameters}
\label{sec:system-parameters}

For SLB6, we jointly fitted TESS primary and secondary events in the Presearch Data Conditioning Simple Aperture Photometry (PDCSAP) light curve, 31 \gaia\ epoch RVs, and 681 along-scan (AL) astrometric CCD measurements in 77 field-of-view transits. One Keplerian orbit, including binary light-travel time, describes the three datasets. The photometry comprises 40 primary and 36 secondary windows, totaling 20,671 quality-zero PDCSAP measurements binned to 10 minutes. Secondary windows were selected by time coverage, with eclipse timing inferred from the shared orbit.

The primary signal is the sum of the positive self-lensing term and the negative geometric transit of the WD, evaluated with the limb-darkened occultation kernel in \texttt{jaxoplanet} \citep{Hattori2024jaxoplanet} and integrated over each exposure. The secondary eclipse is modeled as occultation of a uniformly bright WD disc by the primary. The astrometric model projects the luminous photocentre onto the scan direction of each CCD observation. The orbital AL displacement is this projected angular displacement after removing the position, proper-motion, parallax, and colour terms\footnote{This term accounts for \gaia's colour-dependent centroid shifts due to uncertainty in the adopted source colour.}. We marginalize over local quadratic photometric baselines with an exponential correlated-noise covariance, and over linear astrometric position, proper-motion, colour, and parallax-zero-point terms.
Additional RV and photometric white noise, and both white and same-transit correlated astrometric noise, are inferred. The two signs of $\cos i$ are marginalized explicitly with equal prior weights.

We adopt Gaussian primary-star priors $M_1=1.3622\pm0.2043\,\Msun$, $R_1=1.6083\pm0.2412\,\Rsun$, and $T_1=6630\pm200$~K, based on the \gaia\ DR4 FLAME mass and radius \citep{Creevey2026FLAME} and catalogue effective temperature \citep{GaiaDR4Source}, with broadened uncertainties.
The WD radius follows a finite-temperature carbon--oxygen (CO)-core, thick-hydrogen cooling grid \citep{Bedard2020}, and a hydrogen-atmosphere (DA) WD model \citep{Tremblay2011} and a blackbody primary spectrum set the TESS and \gaia\ flux ratios. The WD-temperature prior is uniform in $\log\Twd$ between 3000 and 40,000~K.

We sampled the posterior with the No-U-Turn Sampler (NUTS) in {\sf NumPyro} \citep{Phan2019NumPyro,Bingham2019Pyro}, using {\sf JAX} \citep{Bradbury2018JAX} on an NVIDIA A100 GPU, with four chains and 1000 warm-up iterations per chain.
Continuation of the same chains yielded 2000 retained draws per chain, for 8000 posterior draws in total.
The minimum bulk effective sample size was 1038 and $\hat R$ was 1.0056. These diagnostics assess sampling within the adopted model.

\begin{figure*}[!htp]
\centering
\makebox[\textwidth][l]{\small\bfseries TIC~272090787 (SLB5)}\par
\includegraphics[width=\textwidth]{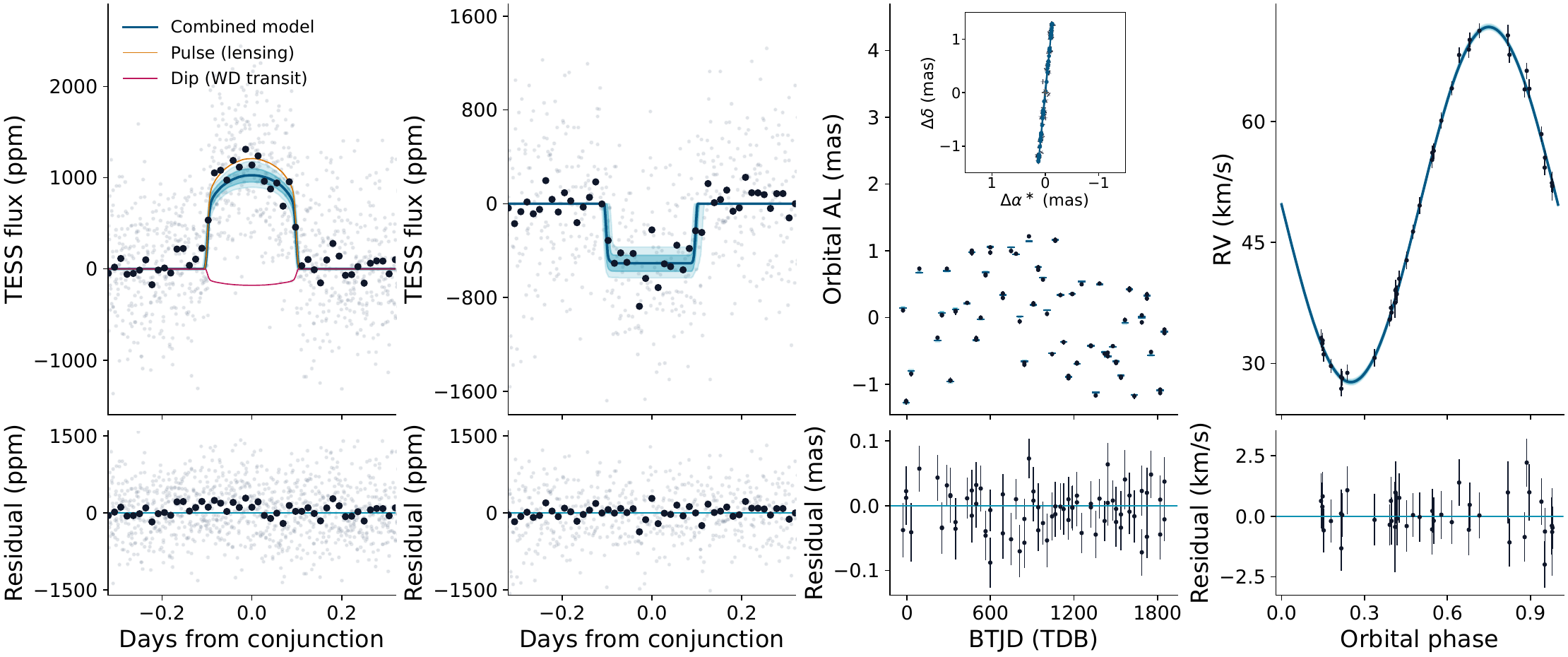}\par\medskip
\makebox[\textwidth][l]{\small\bfseries TIC~382044802 (SLB6)}\par
\includegraphics[width=\textwidth]{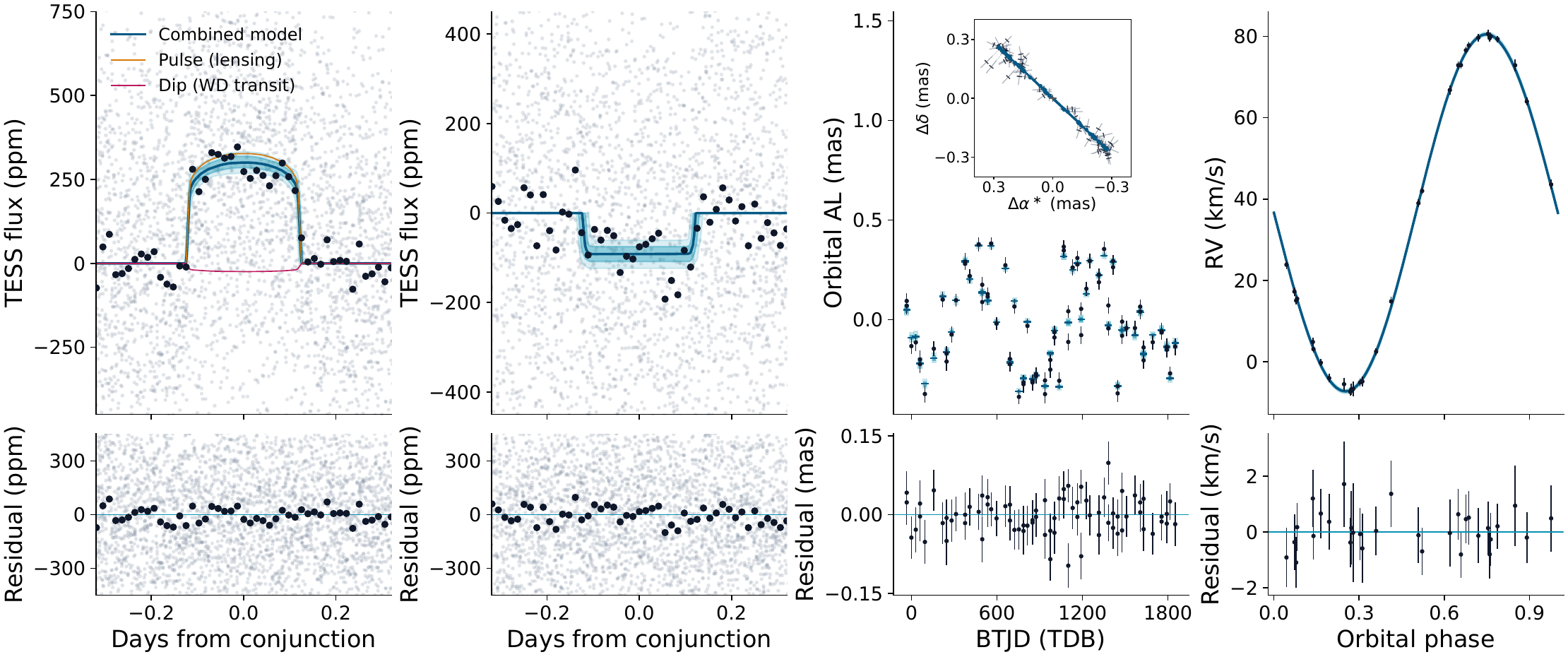}
\caption{{Joint fits to SLB5 (upper block) and SLB6 (lower block). Each block shows, from left to right, primary and secondary TESS photometry, \gaia\ epoch astrometry, and \gaia\ epoch RVs, with residuals below. Photometric points have conditional-mean local quadratic baselines removed: gray points are 10-minute fitted data and black points are 20-minute display bins.
The thick blue curves show posterior medians; thin orange and magenta curves show the component medians for lensing and the WD transit in the primary panels. 
Cyan bands show pointwise 68\% and 95\% model intervals. The AL panels show transit-averaged orbital displacements. 
Blue horizontal ticks show median AL predictions at the actual observation times and scan directions. The insets show coordinatewise median photocentre paths with equal angular scales, east left and north up; crosses mark the barycentres. Following the one-dimensional measurement convention of \citet{Torres2007HR6046}, short black segments indicate allowed positions perpendicular to each scan, dotted links display the AL-panel residuals along each scan, anchored to the median sky positions (blue points in the insets), and gray bars span $\pm1\sigma$ along scan. The unmeasured across-scan coordinates are anchored to the model, so these are not independent two-coordinate measurements. Astrometric intervals include conditional linear nuisance uncertainty; astrometric and RV error bars include the inferred extra noise.}}
\label{fig:tic382044802-joint-fit}
\label{fig:tic272090787-joint-fit}
\end{figure*}

Figure~\ref{fig:tic382044802-joint-fit} (lower block) shows the joint fit, and the inferred parameters are given in Table~\ref{tab:tic382044802-joint-fit}. The inferred WD mass is $\Mwd=1.040^{+0.064}_{-0.066}\,\Msun$. Its uncertainty depends strongly on the primary-mass prior. The posterior correlation between $M_1$ and $\Mwd$ is 0.994.
The orbit is consistent with being circular, with a 95\% posterior upper limit of $e<0.016$.

\begin{table*}[tp]
\centering
\caption{System properties and selected joint-fit parameters. The columns list SLB5 and SLB6 from left to right. Posterior values are medians with 16--84\% intervals. Subscripts 1 and 2 denote the luminous star and WD, respectively.}
\label{tab:tic382044802-joint-fit}
\small
\begin{tabular}{lcc}
\toprule
 & SLB5 & SLB6 \\
\midrule
\multicolumn{3}{l}{\textit{Catalogue properties}} \\
TIC ID & 272090787 & 382044802 \\
\gaia\ source ID & 5213080743808714112 & 4763604543604790272 \\
Primary class (approx.) & G-type dwarf & F-type dwarf \\
$G$ (mag) & 10.540 & 9.907 \\
$T$ (mag) & 10.045 & 9.585 \\
\midrule
\multicolumn{3}{l}{\textit{Joint fit and derived quantities}} \\
$P$ (d) & $79.603105^{+0.000115}_{-0.000113}$ & $21.705295^{+0.000041}_{-0.000044}$ \\
$M_1$ ($\Msun$) & $1.076^{+0.143}_{-0.137}$ & $1.390^{+0.163}_{-0.162}$ \\
$R_1$ ($\Rsun$) & $0.937^{+0.063}_{-0.068}$ & $1.612^{+0.094}_{-0.090}$ \\
$T_1$ (K) & $5792^{+207}_{-206}$ & $6640^{+204}_{-196}$ \\
$M_2$ ($\Msun$) & $0.637^{+0.047}_{-0.046}$ & $1.040^{+0.064}_{-0.066}$ \\
$R_2$ ($\Rsun$) $\,^\dagger$ & $0.01224^{+0.00059}_{-0.00056}$ & $0.00763\pm0.00071$ \\
$T_2$ (K) & $8735^{+1068}_{-944}$ & $12695^{+3899}_{-2262}$ \\
$e$ & $0.0045^{+0.0049}_{-0.0032}$ & $0.0069^{+0.0056}_{-0.0045}$ \\
$K_1$ (km\,s$^{-1}$) & $22.029^{+0.120}_{-0.118}$ & $43.932\pm0.209$ \\
$\gamma$ (km\,s$^{-1}$) & $49.697^{+0.131}_{-0.130}$ & $36.595^{+0.182}_{-0.178}$ \\
$|i-90^\circ|$ (deg) & $0.359^{+0.036}_{-0.039}$ & $0.622^{+0.222}_{-0.324}$ \\
$a$ (au) & $0.4333^{+0.0153}_{-0.0160}$ & $0.2047^{+0.0062}_{-0.0066}$ \\
$\varpi$ (mas) & $8.145\pm0.020$ & $4.328\pm0.020$ \\
$d$ (pc) & $122.78\pm0.30$ & $231.03^{+1.08}_{-1.09}$ \\
Primary peak (ppm) & $1030^{+74}_{-73}$ & $302\pm18$ \\
Secondary depth (ppm) & $507^{+70}_{-69}$ & $92\pm16$ \\
{$t_{\rm cool}$ (Gyr) $\,^\ddagger$} & {$0.98^{+0.25}_{-0.20}$} & {$1.09^{+0.62}_{-0.52}$} \\
\midrule
\multicolumn{3}{l}{{\textit{Noise and calibration parameters}}} \\
{RV jitter, $\sigma_{\rm RV}$ (km\,s$^{-1}$)} & {$0.247^{+0.197}_{-0.167}$} & {$0.163^{+0.178}_{-0.114}$} \\
{Photometric jitter, $\sigma_{\rm phot}$ (ppm)} & {$184^{+17}_{-18}$} & {$60^{+11}_{-13}$} \\
{PDCSAP correlated amplitude, $A_{\rm phot}$ (ppm)} & {$529^{+187}_{-160}$} & {$173^{+52}_{-46}$} \\
{PDCSAP correlation time, $\tau_{\rm phot}$ (d)} & {$0.86^{+0.73}_{-0.49}$} & {$0.91^{+0.67}_{-0.47}$} \\
{AL white jitter, $\sigma_{\rm AL,w}$ ($\mu$as)} & {$40.6^{+6.8}_{-7.8}$} & {$36.7^{+7.8}_{-9.4}$} \\
{AL transit jitter, $\sigma_{\rm AL,tr}$ ($\mu$as)} & {$9.0^{+7.5}_{-6.0}$} & {$6.4^{+6.5}_{-4.6}$} \\
{QLP correlated amplitude, $A_{\rm QLP}$ (ppm)} & {$181^{+98}_{-66}$} & {$\ldots$} \\
{QLP correlation time, $\tau_{\rm QLP}$ (d)} & {$0.80^{+0.77}_{-0.56}$} & {$\ldots$} \\
{QLP error scale, $s_{\rm err,QLP}$} & {$0.929\pm0.027$} & {$\ldots$} \\
{QLP signal scale, $s_{\rm sig,QLP}$} & {$0.965^{+0.073}_{-0.067}$} & {$\ldots$} \\
\bottomrule
\end{tabular}
\par\smallskip
\parbox{0.98\textwidth}{\footnotesize\textit{Notes.} 
$\,^\dagger$: WD radii follow the adopted CO-core, thick-H cooling relation. $\,^\ddagger$: WD cooling ages $t_{\rm cool}$ use the same tracks and exclude progenitor lifetimes.
\par{The $\sigma$ parameters are additional noise standard deviations. The $\sigma_{\rm AL,tr}$ term describes a common offset within each \gaia\ transit; the other $\sigma$ terms describe white noise. Photometric correlated noise has covariance $A^2\exp(-|t-t'|/\tau)$, with separate $(A,\tau)$ for PDCSAP and QLP. The dimensionless QLP scales multiply the photometric error estimates ($s_{\rm err,QLP}$) and the model flux deviation from unity ($s_{\rm sig,QLP}$); ellipses denote terms unused for SLB6. Linear nuisance coefficients are marginalized and omitted. The inclination is reported as $|i-90^\circ|$ because both signs of $\cos i$ are marginalized.}}
\end{table*}

We also analyzed SLB5 with the same joint photometric, RV, and astrometric framework as SLB6, including the DA WD atmosphere, thick-H cooling-radius relation, and blackbody primary spectrum. The fit combines 4710 photometric measurements across 11 primary and six secondary TESS windows, 40 \gaia\ epoch RVs, and 660 AL CCD measurements in 74 transits. Quick-Look Pipeline (QLP) photometry supplements the PDCSAP windows where PDCSAP data are unavailable, with separate noise and signal-calibration parameters. We adopt TIC-based Gaussian primary-star priors of $M_1=1.040\pm0.156\,\Msun$, $R_1=0.9747\pm0.1462\,\Rsun$, and $T_1=5787\pm200$~K. The resulting WD mass is $\Mwd=0.637^{+0.047}_{-0.046}\,\Msun$, and the orbit is nearly circular, with $e=0.0045^{+0.0049}_{-0.0032}$ (Figure~\ref{fig:tic272090787-joint-fit}, upper block; Table~\ref{tab:tic382044802-joint-fit}).


\subsection{Orbital-phase photometric variations}
\label{sec:slb6-phasecurve}

The joint posterior of  SLB6 predicts intrinsic Doppler-beaming and ellipsoidal semi-amplitudes of approximately 422 and 48~ppm as follows: For Doppler beaming, we calculated the photon-weighted coefficient by integrating Doppler-shifted Castelli--Kurucz spectra \citep{CastelliKurucz2003} through the TESS response \citep[see also][]{Zheng2024Beaming}.
At $T_1=6630$~K, the coefficient is $B_{\rm TESS}\simeq2.875$, giving
\begin{equation}
A_{\rm beam}\simeq B_{\rm TESS}\frac{K_1}{c}\simeq422~{\rm ppm}.
\end{equation}
For ellipsoidal variability we use the leading near-circular term $-A_{\rm ellip}\cos(4\pi\phi)$, with primary conjunction at $\phi=0$ and
\begin{equation}
A_{\rm ellip}=\frac{\alpha_{\rm ellip}}{1+f_{\rm TESS}}
\frac{M_2}{M_1}\left(\frac{R_1}{a}\right)^3\sin^2 i,
\end{equation}
where $f_{\rm TESS}=F_2/F_1$ is the TESS-band WD-to-primary flux ratio and $\alpha_{\rm ellip}$ depends on limb and gravity darkening \citep{FaiglerMazeh2011}.
A representative $\alpha_{\rm ellip}=1.3$ gives $A_{\rm ellip}\simeq48$~ppm.

\begin{figure}[!tbp]
\centering
\includegraphics[width=\linewidth]{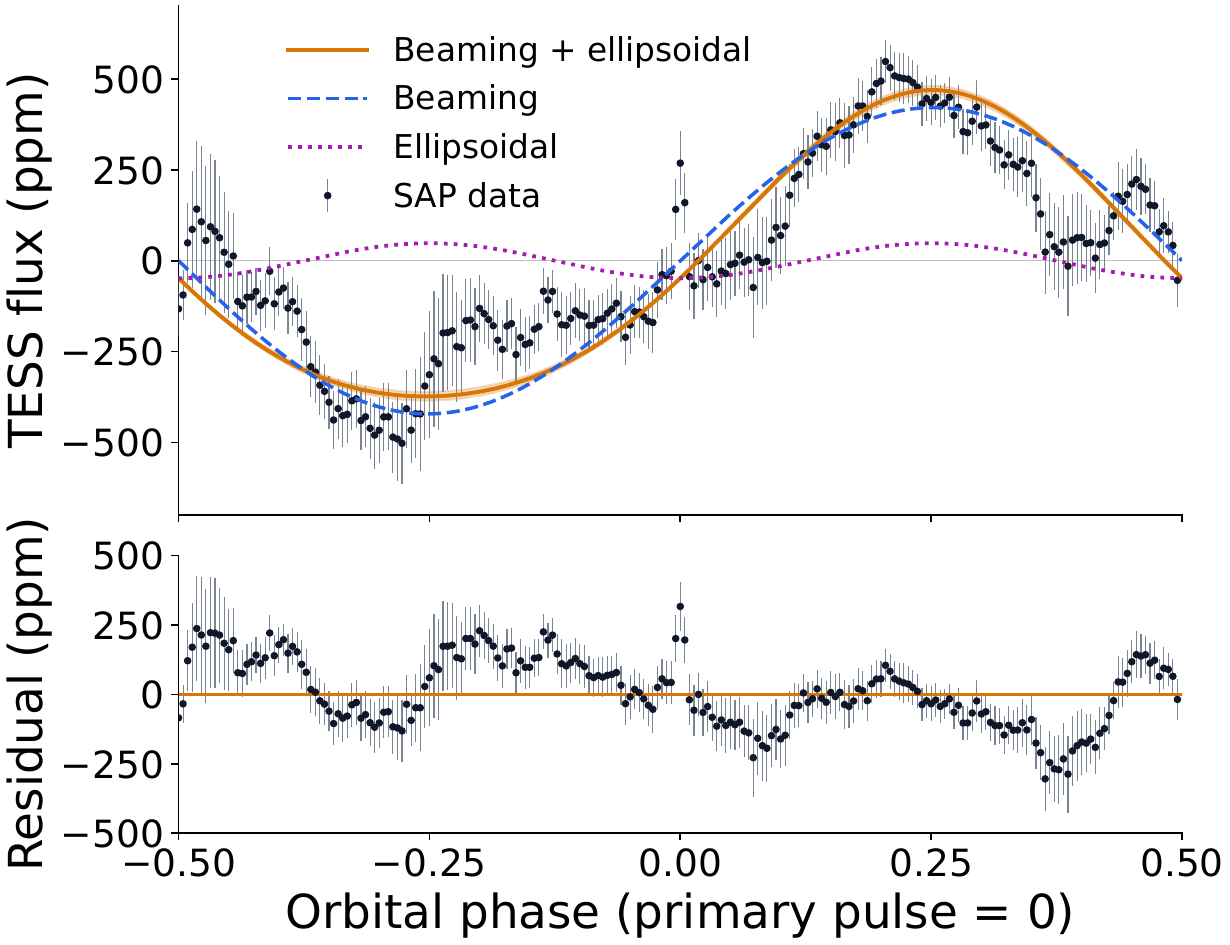}
\caption{
Orbital-phase variability of SLB6 over the full orbit. \textit{Top:} Linearly detrended SAP data and predictions from the joint posterior. The data use 220 equal phase bins, with the pulse centred at $\phi=0$. The orange solid curve is the sum of Doppler beaming (dashed) and ellipsoidal variability (dotted). The curves provide a qualitative consistency check, with orbital parameters and amplitudes fixed by the joint posterior. The orange band spans the conditional 16--84\% interval.
\textit{Bottom:} Data minus the combined prediction, evaluated at the actual observation times and averaged with the same phase-bin weights as the data. }
\label{fig:slb6-phasecurve}
\end{figure}

We compare these predictions with {122,346} quality-zero TESS simple aperture photometry (SAP) measurements in 40 sectors, binned to 10 minutes and  retaining both primary and secondary events. After subtracting a linear baseline in each sector, the dominant phase-folded modulation is consistent in phase and amplitude with Doppler beaming (Figure~\ref{fig:slb6-phasecurve}). The expected ellipsoidal contribution is below the precision of this comparison and is not detected. We retain this as a qualitative consistency check without updating the joint posterior.

\subsection{Comparison of WD cooling ages with stellar ages}
\label{sec:wd-cooling-age}

We estimate the elapsed WD cooling time using the same CO-core, thick-H evolutionary sequences of \citet{Bedard2020} adopted for the WD radius (Montr\'eal model). We map every joint posterior draw of $(M_2,T_2)$ to a cooling age, retaining the mass--temperature correlation. 
This gives $t_{\rm cool}=0.98^{+0.25}_{-0.20}$~Gyr for SLB5 and $1.09^{+0.62}_{-0.52}$~Gyr for SLB6, with 16--84\% posterior intervals. Thus both WDs have cooled for approximately $10^9$~yr. 

As a cooling-model comparison, we map the same joint mass--temperature samples to the BaSTI H-atmosphere, CO-core sequences \citep{Salaris2022WD} with the conductive opacities of \citet{Cassisi2007Conduction}\footnote{We continue the nearest grid slope in $\log t_{\rm cool}$ versus mass and $\log T_2$ outside the supplied tracks; 2.1\% and 17.9\% of the mass samples lie outside $0.54$--$1.10\,\Msun$, respectively. Changing the mass extrapolation to linear in $\log M_2$ or quadratic in $M_2$ changes the age medians and interval endpoints by less than 0.004~Gyr. These are conditional post-processing intervals, not a binary refit with BaSTI radii; model and extrapolation systematics are not included.}. This gives $0.99^{+0.25}_{-0.20}$~Gyr for SLB5 and $1.26^{+0.76}_{-0.62}$~Gyr for SLB6. 
The Montr\'eal model assumes a homogeneous C/O core with equal carbon and oxygen mass fractions, whereas BaSTI adopts C/O profiles based on progenitor evolution and includes C/O phase separation during crystallization and $^{22}$Ne sedimentation in the liquid core. These processes, absent from the adopted Montr\'eal model, release energy and can delay cooling. 

We estimate the primary-star ages with \texttt{jaxstar} \citep{Masuda2022Isochrones,Masuda2023jaxstar} and solar-scaled MIST v1.2 isochrones with $v/v_{\rm crit}=0.4$ \citep{Dotter2016MIST,Choi2016MIST}. The likelihood uses independent Gaussian errors for effective temperature, photospheric [Fe/H], dereddened 2MASS $K_s$ magnitude, and the zero-point-corrected \gaia\ DR4 binary-solution parallax. For SLB6, we adopt $T_{\rm eff}=6523\pm100$~K and $[\mathrm{Fe/H}]=-0.053\pm0.10$ from GALAH DR4 \citep{Buder2025GALAH}. For SLB5, we use the calibrated \gaia\ Radial Velocity Spectrometer (RVS) temperature $5588\pm100$~K and a weak $[\mathrm{Fe/H}]=+0.50\pm0.50$ constraint because of the RVS metallicity-quality flags. We apply fixed extinctions $A_{K_s}=0$ and 0.004~mag for SLB6 and SLB5, respectively.
Both fits use a uniform linear-age prior from 0.01 to 13.8~Gyr, initial [Fe/H] between $-1.0$ and $+0.5$, and four NUTS chains retaining 5000 draws each after 5000 warm-up steps. The resulting isochrone ages are $t_{\rm iso}=2.40^{+0.38}_{-0.42}$~Gyr for SLB6 and $3.67^{+4.52}_{-2.66}$~Gyr for SLB5 (16--84\% intervals). 

\begin{figure}[!tbp]
\centering
\includegraphics[width=\linewidth]{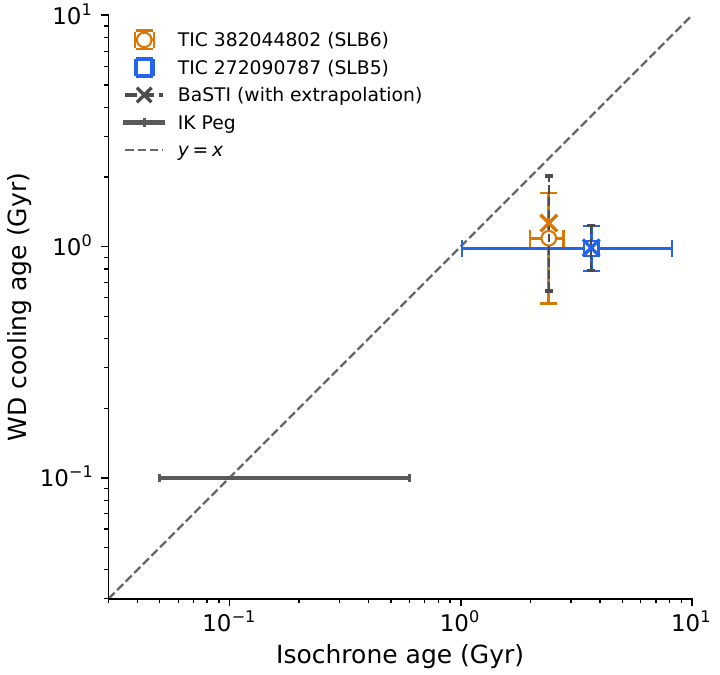}
\caption{WD cooling age versus isochrone age for SLB6 (orange circle) and SLB5 (blue square). Circles and squares show posterior medians; horizontal and vertical bars give the marginal 16--84\% intervals for the isochrone and Montr\'eal thick-H cooling ages, respectively. Crosses and dashed vertical bars show the corresponding BaSTI medians and 16--84\% intervals, including local extrapolation beyond the supplied grid. 
Isochrone ages use a uniform linear-age prior from 0.01 to 13.8~Gyr. The gray segment shows the stellar-model age range of 0.05--0.60~Gyr for IK~Peg \citep{Wonnacott1994IKPeg} at its approximate WD cooling age of $\sim0.1$~Gyr \citep{Hallakoun2026ApJ}.}
\label{fig:wd-cooling-age}
\end{figure}

Figure~\ref{fig:wd-cooling-age} compares the WD cooling ages derived above with the isochrone ages of the main-sequence stars. For both SLB5 and SLB6, we find no clear inconsistency between the isochrone and cooling ages.\footnote{The quantity that should strictly agree with the isochrone age is the sum of the WD cooling age and the lifetime of its progenitor. For SLB5, accounting for it would further improve the agreement, whereas for SLB6 the progenitor lifetime is sufficiently short that its contribution is negligible.}

\section{Discussion}

\subsection{SLBs in the WD mass -- orbital period plane}
\label{sec:period-mass-plane}

\begin{figure*}[!htp]
\centering
\includegraphics[width=\textwidth]{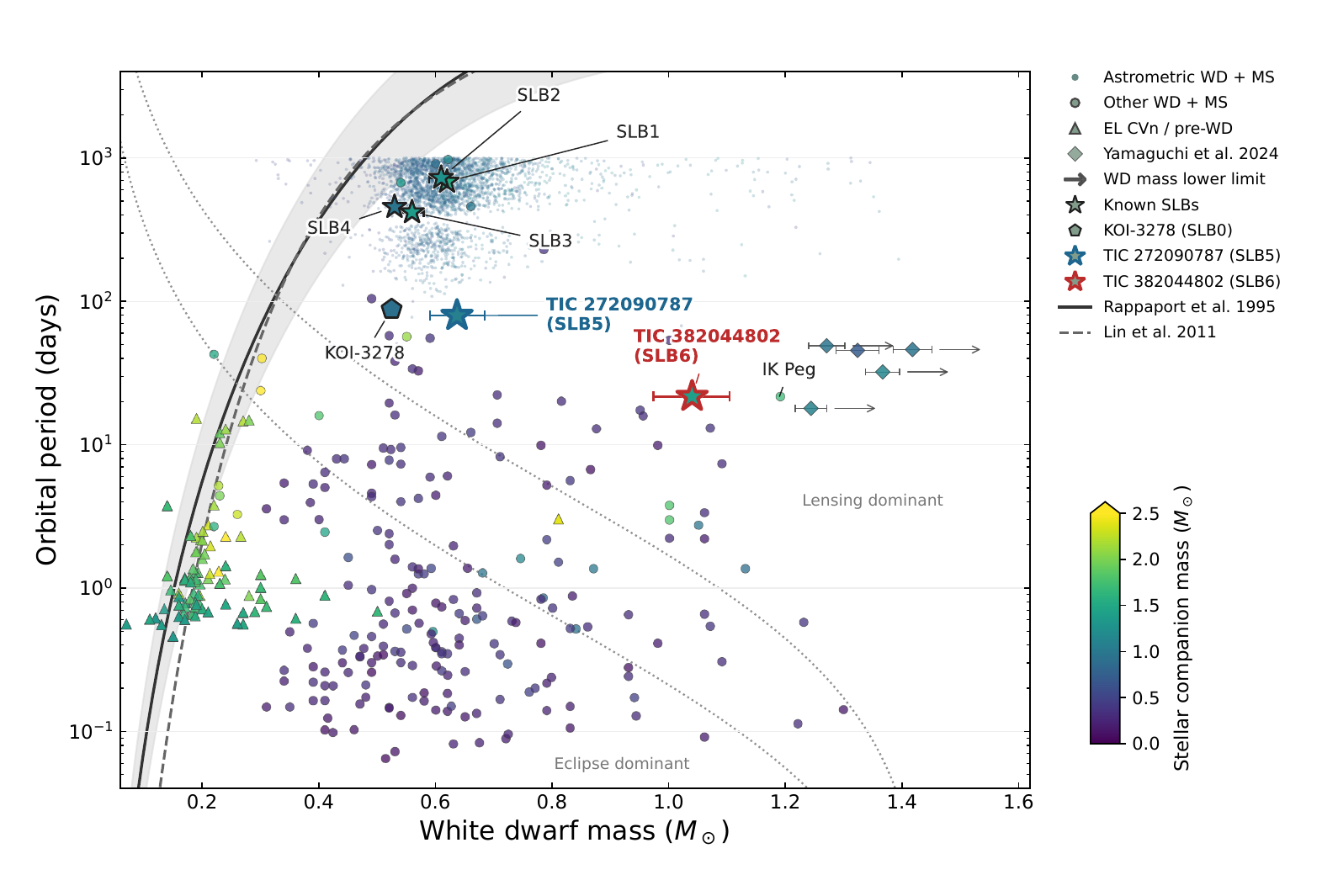}
\caption{Orbital period versus white dwarf mass, updating the comparison based on Figure~8 of \citetalias{2018AJ....155..144K} with SLBs 5 and 6.
The red-outlined star shows SLB6 from the joint fit to primary/secondary photometry, epoch RVs and epoch astrometry, and the blue-outlined star shows the corresponding result for SLB5 in Table~\ref{tab:tic382044802-joint-fit}.
Their error bars give the 16--84\% posterior intervals, conditional on the stellar priors and WD cooling models.
The background uses the \citet{vanSon2026} catalogue snapshot; small points, circles, and triangles denote astrometric WD--MS candidates, other WD--MS systems, and EL~CVn/pre-WD systems, respectively.
Diamonds  mark the five ultramassive WD candidates of \citet{Yamaguchi2024Ultramassive}. J1314+3818 has a measured mass of $1.324\pm0.037\,\Msun$ from joint astrometry--RV modeling; rightward arrows identify RV-based lower mass limits for the other four systems. Horizontal bars show the quoted uncertainties on the measured mass or lower limits. J0144+5106 and J2013+1734 \citep{Shiraishi2026} and CPD$-$65~264 \citep{Hernandez2022} are shown as circles.
Colour encodes the stellar companion mass.
The five literature self-lensing systems retain the adopted updates from \citet{Yahalomi2019,Masuda2020,Yamaguchi2024Triple}; KOI-3278 (SLB0) is shown as a pentagon.
The solid curve and shaded factor-of-2.4 range show the \citet{Rappaport1995} relation; the dashed curve shows \citet{Lin2011}.
Dotted curves indicate lensing-to-occultation amplitude ratios of 2 and $1/2$ for a circular orbit, a $1\,\Msun$ primary, and the \citet{Nauenberg1972} zero-temperature WD mass--radius relation.
}
\label{fig:slb6-period-mass}
\end{figure*}

Figure~\ref{fig:slb6-period-mass} places the new TESS SLBs in the orbital-period--white-dwarf-mass plane alongside previously reported WD--MS binaries.
SLB6 has a shorter period and a more massive WD than the other highlighted self-lensing systems. 

Both systems lie in a sparsely sampled region of the period--mass plane for WD binaries with F/G-type companions. At periods of tens of days, astrometric orbits are relatively small, while traditional RV searches for post-CE binaries favor shorter periods with larger velocity variations. Their luminous main-sequence companions also outshine the WDs at optical wavelengths, hindering identification through composite spectra \citep{Shahaf2024,Yamaguchi2024Ultramassive}. Self-lensing provides a complementary means of finding and characterizing such systems.


SLB5 resembles KOI-3278 in orbital period but contains a somewhat more massive WD. SLB6 has a period similar to that of IK~Peg and falls within the $18$--$49$ day range of the binaries with probable ultramassive WDs reported by \citet{Yamaguchi2024Ultramassive}, although its WD is less massive. Its WD mass is comparable to those inferred for J0144+5106 and J2013+1734, which have much shorter periods of $1.37$ and $2.76$ days \citep{Shiraishi2026}. For SLB6, the self-lensing geometry constrains the orbital inclination without the tidal-synchronization assumption used for those two candidates.

Both systems lie well away from the canonical mass--period relations for stable mass transfer, suggesting that they are WD–MS binaries that have undergone CE evolution (see Section \ref{sec:formation} for details).  \footnote{Stable mass transfer from intermediate-mass donors can also produce WD binaries outside the canonical mass--period relation \citep{2026ApJ..1009...74Z}. Whether this channel can reproduce the properties of SLB5 and SLB6 requires dedicated modeling.}

\subsection{Formation Pathways of SLBs}
\label{sec:formation}

The locations of SLB5 and SLB6 in the WD-mass--orbital-period plane, together with their nearly circular orbits, are all consistent with SLB5 and SLB6 being MS--WD binaries formed through CE evolution. In this section, we examine their possible formation pathways in more detail, with reference to previously known systems with similar binary properties.


For SLB5, the combination of its relatively long orbital period of $\simeq 80$ days and its relatively low WD mass of $\simeq 0.64\,M_\odot$ is noteworthy. In general, these two properties place competing constraints on CE evolution: producing a low-mass WD requires the envelope to be removed relatively early on the asymptotic giant branch (AGB), before substantial core growth has occurred, whereas retaining a wide post-CE orbit generally favors a more evolved AGB donor with a more extended and weakly bound envelope that can be ejected with relatively little orbital shrinkage \citep{Zorotovic2014}.

A representative example of this tension is KOI-3278, which contains a $0.525\,M_\odot$ WD in an $\simeq 88$ day orbit. Its formation has been explained either by invoking additional energy sources for envelope ejection \citep{Zorotovic2014} or by triggering CE evolution during the short-lived first helium-shell flash on the evolved AGB \citep{Belloni2024}. SLB5 lies in a similar region of parameter space, but its larger WD mass may make it a less extreme case, allowing the progenitor to evolve further along the AGB before CE evolution.


For SLB6, its massive WD allows a formation pathway involving a more evolved AGB progenitor, whose loosely bound envelope can be ejected with relatively little orbital shrinkage. The massive WD itself, however, can arise through multiple evolutionary channels. A WD mass of $\simeq 1.0\,M_\odot$ would naively point to an intermediate-mass AGB progenitor of roughly $\sim 5$-$6\,M_\odot$, which could reach a highly evolved AGB phase before envelope ejection. Alternatively, massive WDs can be produced through stellar mergers. 

A useful diagnostic for distinguishing between these formation channels is the Ba abundance of the present-day main-sequence companion. In MS--WD binaries, the main-sequence star can be enriched in $s$-process elements through accretion from the AGB progenitor of the WD \citep{Yamaguchi2026PASP}. Among these elements, Ba is particularly useful because it is readily measurable and its production depends strongly on the AGB progenitor mass. In low-mass AGB stars, the $^{13}$C neutron source efficiently produces second-peak $s$-process elements such as Ba, whereas in intermediate-mass AGB stars the $^{22}$Ne neutron source becomes dominant and the cumulative neutron exposure is smaller, resulting in weaker Ba production \citep{Karakas2014PASA, Karakas2016ApJ}. The presence or absence of Ba enrichment can therefore provide useful information on the progenitor of a massive WD \citep{Rekhi2024ApJ, Yamaguchi2026PASP}.

The Ba abundance of SLB6 is measured to be $[\mathrm{Ba/Fe}]=0.068 \pm 0.059$ by GALAH DR4, showing no evidence for significant Ba enrichment. This is qualitatively consistent with formation from an intermediate-mass AGB progenitor and hence with a relatively straightforward CE origin for its massive WD. This contrasts with IK Peg, which has a broadly similar binary configuration but shows strong Ba enrichment, motivating a scenario in which its massive WD was produced through a merger, potentially in an initially hierarchical triple system \citep{Hallakoun2026ApJ}. In this sense, SLB6 may provide a useful benchmark for massive-WD post-CE binaries formed through the conventional intermediate-mass AGB channel. This interpretation is also consistent with the lack of a clear discrepancy between the WD cooling age and the isochrone age of the main-sequence star (Section~\ref{sec:wd-cooling-age}).

\subsection{Evolutionary Outcomes of SLBs}
\label{sec:outcome}

Both SLB5 and SLB6 are sufficiently wide that their main-sequence companions are expected to fill their Roche lobes only after ascending the red giant branch, but still before helium ignition. The resulting mass transfer is likely to become dynamically unstable, leading to a second CE phase. Although the systems may merge during this phase, successful envelope ejection would instead produce CO+He double-WD binaries. For SLB5, the surviving system would likely consist of the present $\sim 0.6\,M_\odot$ CO WD and a $\sim0.3$--$0.4\,M_\odot$ He WD, whereas SLB6 would likely contain the present $\sim1.0\,M_\odot$ CO WD and a low-mass He WD.

If sufficiently compact, these double-WD binaries would subsequently shrink through gravitational-wave radiation. Whether they eventually reach contact depends sensitively on the post-CE separation, but possible outcomes include stable mass transfer leading to an AM CVn system or an unstable interaction leading to a WD merger \citep{Marsh2004MNRAS}. For SLB6 in particular, the relatively massive $\sim1.0\,M_\odot$ CO WD makes another outcome possible: helium transfer from the low-mass He WD could potentially trigger a double-detonation Type Ia supernova \citep{Fink2010A&A, Guillochon2010, Pakmor2014, Tanikawa2018, Tanikawa2019}, and produce hypervelocity WDs \citep{Shen2018ApJ, El-Badry_2023OJAp....6E..28}. Although the ultimate fates of individual systems remain uncertain, systems such as SLB5 and SLB6 may help constrain the population of post-CE binaries.

\section{Summary}

Our TESS search of 14,344 \gaia\ DR4-selected sources identified SLB5 and SLB6, with orbital periods of 79.6 and 21.7 days. Joint modeling of the self-lensing pulses, secondary eclipses, epoch RVs, and epoch astrometry yields WD masses of approximately $0.64$ and $1.04\,\Msun$, respectively. Both WDs have model-dependent cooling ages near 1 Gyr. SLB6 also exhibits orbital modulation consistent with Doppler beaming. Their nearly circular orbits and positions in the WD mass--period plane favor a common-envelope origin, with SLB6's lack of significant Ba enrichment consistent with an intermediate-mass AGB progenitor. Both systems could become CO+He double-WD binaries if they survive a second common-envelope phase. Their $G$-band fluxes, approximately 20 and 40 times the median of the \textit{Kepler} SLB sample, make them promising targets for detailed tests of post-common-envelope evolution.

\section*{Code availability and reproducibility}
The \texttt{GaiaTessSLB} analysis code, retained inputs, posterior samples, and figure-generation scripts are made public\footnote{\url{https://github.com/HajimeKawahara/GaiaTessSLB}.}. The repository records software versions, input and source-file hashes, and commands for refitting or regenerating figures from saved results. We document model assumptions and analysis decisions using Model Contracts and Evidence Graphs (MCEG; schema version 0.6)\footnote{\url{https://github.com/HajimeKawahara/mceg}}. MCEG links a model's claims, assumptions, and applicability limits to evidence and assessments, so readers and AI assistants can trace the reasoning and revisit unresolved questions.

\begin{acknowledgements}

This study was supported by JSPS KAKENHI grant Nos. 26H02072, 26K00752, and 26H02074 (H.K.), No. 26KJ0211 (T.T.), and Nos. 24K07040 and 25K01035 (A.T.).

We acknowledge the \gaia\ data provided by ESA and processed by the Gaia Data Processing and Analysis Consortium (DPAC) \citep{GaiaMission2016,GaiaDR4Release2026}. National institutions fund DPAC, notably those participating in the Gaia Multilateral Agreement.

TESS observations were retrieved through the Mikulski Archive for Space Telescopes (MAST) at the Space Telescope Science Institute (STScI). The NASA Explorer Program supports US participation in TESS. The Association of Universities for Research in Astronomy operates STScI under NASA contract NAS5--26555.

We used the NASA/IPAC Infrared Science Archive (IRSA), operated at Caltech with NASA support, for 2MASS and AllWISE products. The 2MASS survey \citep{Skrutskie2006TwoMASS} joins the University of Massachusetts with IPAC/Caltech and is funded by NASA and NSF. AllWISE combines observations from WISE \citep{Wright2010WISE}, a UCLA--JPL/Caltech project, and NEOWISE \citep{Mainzer2011NEOWISE}, a JPL/Caltech project; both missions receive NASA funding.

We used GALAH DR4 \citep{Buder2025GALAH}, based on Australian Astronomical Observatory observations and distributed through AAO Data Central. We acknowledge the Gamilaraay custodians of the Anglo-Australian Telescope site and honour their Elders, past and present.

The authors used ChatGPT and Codex (OpenAI; GPT-6.2 Astra) to assist with code development, data analysis, visualization, manuscript drafting, translation, and language editing. All AI-assisted work was conducted under human supervision. The authors verified the scientific results and manuscript content and take full responsibility for the final publication.
\end{acknowledgements}
\facilities{Gaia, TESS, 2MASS, WISE, NEOWISE, AAT (HERMES), IRSA}
\bibliography{sample701}

@MISC{Hattori2024jaxoplanet,
       author = {Hattori, Soichiro and Garcia, Lionel and Murray, Catriona and
                 Dong, Jiayin and Dholakia, Shashank and Degen, David and
                 Foreman-Mackey, Daniel},
        title = {{exoplanet-dev/jaxoplanet: Astronomical time series analysis with JAX}},
         year = {2024},
        month = mar,
    publisher = {Zenodo},
          doi = {10.5281/zenodo.10736936},
          url = {https://doi.org/10.5281/zenodo.10736936}
}

@MISC{Bradbury2018JAX,
       author = {Bradbury, James and Frostig, Roy and Hawkins, Peter and
                 Johnson, Matthew James and Katariya, Yash and Leary, Chris and
                 Maclaurin, Dougal and Necula, George and Paszke, Adam and
                 Vander{P}las, Jake and Wanderman-{M}ilne, Skye and Zhang, Qiao},
        title = {{JAX}: composable transformations of {P}ython+{N}um{P}y programs},
         year = {2018},
          url = {https://github.com/jax-ml/jax}
}

@ARTICLE{Phan2019NumPyro,
       author = {Phan, Du and Pradhan, Neeraj and Jankowiak, Martin},
        title = {{Composable Effects for Flexible and Accelerated Probabilistic Programming in NumPyro}},
      journal = {arXiv e-prints},
         year = {2019},
        pages = {arXiv:1912.11554},
          doi = {10.48550/arXiv.1912.11554},
archivePrefix = {arXiv},
       eprint = {1912.11554},
 primaryClass = {stat.ML}
}

@ARTICLE{Bingham2019Pyro,
       author = {Bingham, Eli and Chen, Jonathan P. and Jankowiak, Martin and
                 Obermeyer, Fritz and Pradhan, Neeraj and Karaletsos, Theofanis and
                 Singh, Rohit and Szerlip, Paul A. and Horsfall, Paul and Goodman, Noah D.},
        title = {{Pyro: Deep Universal Probabilistic Programming}},
      journal = {Journal of Machine Learning Research},
         year = {2019},
       volume = {20},
        pages = {28:1--28:6},
          url = {https://jmlr.org/papers/v20/18-403.html}
}

@ARTICLE{Creevey2026FLAME,
       author = {{Creevey}, O. L. and {Casamiquela}, L. and {Lebreton}, Y. and others},
        title = {{Stellar masses and ages in Gaia Data Release 4 from the Final Luminosity Age Mass Estimator algorithm}},
      journal = {\aap},
         year = {2026},
       volume = {714},
        pages = {A344},
          doi = {10.1051/0004-6361/202661086},
archivePrefix = {arXiv},
       eprint = {2607.00264},
 primaryClass = {astro-ph.SR}
}

@ARTICLE{Zheng2024Beaming,
       author = {{Zheng}, Chuanjie and {Huang}, Yang and {Liu}, Jifeng and others},
        title = {{Direct Method to Compute Doppler Beaming Factors in Binary Stars}},
      journal = {\apj},
         year = {2024},
       volume = {972},
        pages = {151},
archivePrefix = {arXiv},
       eprint = {2408.01033},
 primaryClass = {astro-ph.SR},
       adsurl = {https://ui.adsabs.harvard.edu/abs/2024ApJ...972..151Z}
}

@ARTICLE{FaiglerMazeh2011,
       author = {{Faigler}, S. and {Mazeh}, T.},
        title = {{Photometric detection of non-transiting short-period low-mass companions through the beaming, ellipsoidal and reflection effects in Kepler and CoRoT light curves}},
      journal = {\mnras},
         year = {2011},
       volume = {415},
        pages = {3921--3928},
          doi = {10.1111/j.1365-2966.2011.19011.x}
}

@INPROCEEDINGS{CastelliKurucz2003,
       author = {{Castelli}, F. and {Kurucz}, R. L.},
        title = {{New Grids of ATLAS9 Model Atmospheres}},
    booktitle = {{Modelling of Stellar Atmospheres}},
       series = {IAU Symposium},
       volume = {210},
         year = {2003},
        pages = {A20},
archivePrefix = {arXiv},
       eprint = {astro-ph/0405087}
}

@ARTICLE{2026arXiv261113502S,
       author = {{Shi}, Yanxu and {Ge}, Hongwei and {Belloni}, Diogo and {Jiang}, Dengkai and {Chen}, Hailiang and {Han}, Zhanwen},
        title = "{Thermal-pulse-resolved Binary Population Synthesis with Detailed Stellar Models: Implications for Long-period WD+MS Formation}",
      journal = {arXiv e-prints},
         year = 2026,
        month = nov,
          eid = {arXiv:2611.13502},
        pages = {arXiv:2611.13502},
          doi = {10.48550/arXiv.2611.13502},
archivePrefix = {arXiv},
       eprint = {2611.13502},
 primaryClass = {astro-ph.SR},
       adsurl = {https://scixplorer.org/abs/2026arXiv261113502S}
}

@ARTICLE{2026ApJ..1009...74Z,
       author = {{Zheng}, Rizhong and {Ge}, Hongwei and {Tout}, Christopher A. and {Chen}, Hailiang and {Li}, Zhenwei and {Jiang}, Dengkai and {Li}, Chengyuan and {Tian}, Zhijia and {Ma}, Bo and {Zhang}, Lifu and et al.},
        title = "{Mass-Orbital Period Distribution of Massive White Dwarfs Formed through Stable Mass Transfer}",
      journal = {\apj},
         year = 2026,
        month = sep,
       volume = {1009},
       number = {1},
          eid = {74},
        pages = {74},
          doi = {10.3847/1538-4357/ae9d74},
archivePrefix = {arXiv},
       eprint = {2606.06141},
 primaryClass = {astro-ph.SR},
       adsurl = {https://scixplorer.org/abs/2026ApJ..1009...74Z}
}

@ARTICLE{1969ApJ...156.1013T,
       author = {{Trimble}, Virginia L. and {Thorne}, Kip S.},
        title = "{Spectroscopic Binaries and Collapsed Stars}",
      journal = {\apj},
         year = 1969,
        month = jun,
       volume = {156},
        pages = {1013},
          doi = {10.1086/150032},
       adsurl = {https://scixplorer.org/abs/1969ApJ...156.1013T}
}

@ARTICLE{2018AJ....155..144K,
       author = {{Kawahara}, Hajime and {Masuda}, Kento and {MacLeod}, Morgan and {Latham}, David W. and {Bieryla}, Allyson and {Benomar}, Othman},
        title = "{Discovery of Three Self-lensing Binaries from Kepler}",
      journal = {\aj},
         year = 2018,
        month = mar,
       volume = {155},
       number = {3},
          eid = {144},
        pages = {144},
          doi = {10.3847/1538-3881/aaaaaf},
archivePrefix = {arXiv},
       eprint = {1801.07874},
 primaryClass = {astro-ph.SR},
       adsurl = {https://scixplorer.org/abs/2018AJ....155..144K}
}

@ARTICLE{Leibovitz1971,
       author = {{Leibovitz}, C. and {Hube}, D.~P.},
        title = "{On the Detection of Black Holes}",
      journal = {\aap},
         year = 1971,
        month = nov,
       volume = {15},
        pages = {251},
       adsurl = {https://ui.adsabs.harvard.edu/abs/1971A&A....15..251L}
}

@ARTICLE{Maeder1973,
       author = {{Maeder}, A.},
        title = "{Light Curves of the Gravitational Lens-like Action for Binaries with Degenerate Stars}",
      journal = {\aap},
         year = 1973,
        month = jul,
       volume = {26},
        pages = {215},
       adsurl = {https://ui.adsabs.harvard.edu/abs/1973A&A....26..215M}
}

@ARTICLE{Kruse2014,
       author = {{Kruse}, Ethan and {Agol}, Eric},
        title = "{KOI-3278: A Self-Lensing Binary Star System}",
      journal = {Science},
         year = 2014,
        month = apr,
       volume = {344},
       number = {6181},
        pages = {275-277},
          doi = {10.1126/science.1251999},
archivePrefix = {arXiv},
       eprint = {1404.4379},
 primaryClass = {astro-ph.SR},
       adsurl = {https://ui.adsabs.harvard.edu/abs/2014Sci...344..275K}
}

@ARTICLE{Masuda2019,
       author = {{Masuda}, Kento and {Kawahara}, Hajime and {Latham}, David W. and {Bieryla}, Allyson and {Kunitomo}, Masanobu and {MacLeod}, Morgan and {Aoki}, Wako},
        title = "{Self-lensing Discovery of a 0.2 M $_{{\ensuremath{\odot}}}$ White Dwarf in an Unusually Wide Orbit around a Sun-like Star}",
      journal = {\apjl},
         year = 2019,
        month = aug,
       volume = {881},
       number = {1},
          eid = {L3},
        pages = {L3},
          doi = {10.3847/2041-8213/ab321b},
archivePrefix = {arXiv},
       eprint = {1907.07656},
 primaryClass = {astro-ph.SR},
       adsurl = {https://ui.adsabs.harvard.edu/abs/2019ApJ...881L...3M}
}

@ARTICLE{Yamaguchi2024Triple,
       author = {{Yamaguchi}, Natsuko and {El-Badry}, Kareem and {Ciardi}, David R. and {Latham}, David W. and {Masuda}, Kento and {Bieryla}, Allyson and {Clark}, Catherine A. and {Condon}, Samuel S.},
        title = "{No Longer Impossible: The Self-lensing Binary KIC 8145411 is a Triple}",
      journal = {\pasp},
         year = 2024,
        month = jul,
       volume = {136},
       number = {7},
          eid = {074201},
        pages = {074201},
          doi = {10.1088/1538-3873/ad5ebd},
archivePrefix = {arXiv},
       eprint = {2405.00780},
 primaryClass = {astro-ph.SR},
       adsurl = {https://ui.adsabs.harvard.edu/abs/2024PASP..136g4201Y}
}

@ARTICLE{Shahaf2024,
       author = {{Shahaf}, S. and {Hallakoun}, N. and {Mazeh}, T. and {Ben-Ami}, S. and {Rekhi}, P. and {El-Badry}, K. and {Toonen}, S.},
        title = "{Triage of the Gaia DR3 astrometric orbits. II. A census of white dwarfs}",
      journal = {\mnras},
         year = 2024,
        month = apr,
       volume = {529},
       number = {4},
        pages = {3729-3743},
          doi = {10.1093/mnras/stae773},
archivePrefix = {arXiv},
       eprint = {2309.15143},
 primaryClass = {astro-ph.SR},
       adsurl = {https://ui.adsabs.harvard.edu/abs/2024MNRAS.529.3729S}
}

@ARTICLE{Belloni2024,
       author = {{Belloni}, Diogo and {Schreiber}, Matthias R. and {Zorotovic}, Monica},
        title = "{Formation of long-period post-common-envelope binaries. II. Explaining the self-lensing binary KOI 3278}",
      journal = {\aap},
         year = 2024,
        month = jul,
       volume = {687},
          eid = {A12},
        pages = {A12},
          doi = {10.1051/0004-6361/202449320},
archivePrefix = {arXiv},
       eprint = {2401.17510},
 primaryClass = {astro-ph.SR},
       adsurl = {https://ui.adsabs.harvard.edu/abs/2024A&A...687A..12B}
}

@ARTICLE{Yamaguchi2024Formation,
       author = {{Yamaguchi}, Natsuko and {El-Badry}, Kareem and {Rees}, Natalie R. and {Shahaf}, Sahar and {Mazeh}, Tsevi and {Andrae}, Ren{\'e}},
        title = "{Wide Post-common Envelope Binaries from Gaia: Orbit Validation and Formation Models}",
      journal = {\pasp},
         year = 2024,
        month = aug,
       volume = {136},
       number = {8},
          eid = {084202},
        pages = {084202},
          doi = {10.1088/1538-3873/ad6809},
archivePrefix = {arXiv},
       eprint = {2405.06020},
 primaryClass = {astro-ph.SR},
       adsurl = {https://ui.adsabs.harvard.edu/abs/2024PASP..136h4202Y}
}

@ARTICLE{Sorabella2024,
       author = {{Sorabella}, Nicholas M. and {Laycock}, Silas G.~T. and {Christodoulou}, Dimitris M. and {Bhattacharya}, Sayantan},
        title = "{The First TESS Self-lensing Pulses: Revisiting KIC 12254688}",
      journal = {\apjl},
         year = 2024,
        month = feb,
       volume = {961},
       number = {2},
          eid = {L45},
        pages = {L45},
          doi = {10.3847/2041-8213/ad19dc},
archivePrefix = {arXiv},
       eprint = {2401.01477},
 primaryClass = {astro-ph.SR},
       adsurl = {https://ui.adsabs.harvard.edu/abs/2024ApJ...961L..45S}
}

@ARTICLE{Yamaguchi2024TESS,
       author = {{Yamaguchi}, Natsuko and {El-Badry}, Kareem and {Sorabella}, Nicholas M.},
        title = "{A Search for Self-lensing Binaries with TESS and Constraints on their Occurrence Rate}",
      journal = {\pasp},
         year = 2024,
        month = dec,
       volume = {136},
       number = {12},
          eid = {124202},
        pages = {124202},
          doi = {10.1088/1538-3873/ad9955},
archivePrefix = {arXiv},
       eprint = {2410.13939},
 primaryClass = {astro-ph.SR},
       adsurl = {https://ui.adsabs.harvard.edu/abs/2024PASP..136l4202Y}
}

@MISC{GaiaDR4Source,
       author = {{European Space Agency}},
        title = {{Gaia Data Release 4 Documentation, Section 25.1.1: gaia\_source}},
         year = {2026},
      version = {1.0},
    publisher = {ESA},
          url = {https://gea.esac.esa.int/archive/documentation/GDR4/Gaia_archive/chap_datamodel/sec_dm_main_source_catalogue/ssec_dm_gaia_source.html},
         note = {Accessed 2026 December 8}
}

@MISC{GaiaDR4NSS,
       author = {{European Space Agency}},
        title = "{Gaia Data Release 4 Documentation, Section 25.10.12: nss\_two\_body\_orbit}",
         year = 2026,
      version = {1.0},
    publisher = {ESA},
          url = {https://gea.esac.esa.int/archive/documentation/GDR4/Gaia_archive/chap_datamodel/sec_dm_non--single_stars/ssec_dm_nss_two_body_orbit.html},
         note = {Accessed 2026 December 7}
}

@MISC{Aryg2026,
       author = {{Aryg}, Gary},
        title = "{Reproduction archive: A Self-lensing White Dwarf 123 pc Away: TESS Pulses and Occultations in the Gaia Astrometric Binary TIC 272090787}",
         year = 2026,
        month = nov,
      version = {1.0},
    publisher = {Zenodo},
          doi = {10.5281/zenodo.24505735},
          url = {https://doi.org/10.5281/zenodo.24505735}
}

@ARTICLE{Bedard2020,
  author = {{B{\'e}dard}, A. and {Bergeron}, P. and {Brassard}, P. and {Fontaine}, G.},
  title = {{On the Spectral Evolution of Hot White Dwarf Stars. I. A Detailed Model Atmosphere Analysis of Hot White Dwarfs from SDSS DR12}},
  year = {2020},
  journal = {\apj},
  volume = {901},
  pages = {93},
  doi = {10.3847/1538-4357/abafbe},
  archivePrefix = {arXiv},
  eprint = {2008.07469},
  primaryClass = {astro-ph.SR},
  adsurl = {https://ui.adsabs.harvard.edu/abs/2020ApJ...901...93B}
}

@ARTICLE{Yahalomi2019,
  author = {{Yahalomi}, Daniel A. and {Shvartzvald}, Yossi and {Agol}, Eric and {Shporer}, Avi and {Latham}, David W. and {Kruse}, Ethan and {Brewer}, John M. and {Buchhave}, Lars A. and {Fulton}, Benjamin J. and {Howard}, Andrew W. and {Isaacson}, Howard and {Petigura}, Erik A. and {Quinn}, Samuel N.},
  title = {{The Mass of the White Dwarf Companion in the Self-lensing Binary KOI-3278: Einstein versus Newton}},
  year = {2019},
  journal = {\apj},
  volume = {880},
  pages = {33},
  doi = {10.3847/1538-4357/ab2649},
  archivePrefix = {arXiv},
  eprint = {1904.11063},
  primaryClass = {astro-ph.SR},
  adsurl = {https://ui.adsabs.harvard.edu/abs/2019ApJ...880...33Y}
}

@INPROCEEDINGS{Masuda2020,
  author = {{Masuda}, Kento and {Kawahara}, Hajime and {Latham}, David W. and {Bieryla}, Allyson and {MacLeod}, Morgan and {Kunitomo}, Masanobu and {Benomar}, Othman and {Aoki}, Wako},
  title = {{Four new self-lensing binaries from Kepler : Radial velocity characterization and astrophysical implications}},
  year = {2020},
  booktitle = {{White Dwarfs as Probes of Fundamental Physics and Tracers of Planetary, Stellar and Galactic Evolution}},
  series = {{IAU Symposium}},
  volume = {357},
  pages = {215--219},
  doi = {10.1017/s1743921320000915},
  archivePrefix = {arXiv},
  eprint = {2001.04448},
  primaryClass = {astro-ph.SR},
  adsurl = {https://ui.adsabs.harvard.edu/abs/2020IAUS..357..215M}
}

@ARTICLE{Rappaport1995,
  author = {{Rappaport}, S. and {Podsiadlowski}, Ph. and {Joss}, P. C. and {Di Stefano}, R. and {Han}, Z.},
  title = {{The relation between white dwarf mass and orbital period in wide binary radio pulsars}},
  year = {1995},
  journal = {\mnras},
  volume = {273},
  pages = {731--741},
  doi = {10.1093/mnras/273.3.731},
  adsurl = {https://ui.adsabs.harvard.edu/abs/1995MNRAS.273..731R}
}

@ARTICLE{Lin2011,
  author = {{Lin}, Jinrong and {Rappaport}, S. and {Podsiadlowski}, Ph. and {Nelson}, L. and {Paxton}, B. and {Todorov}, P.},
  title = {{LMXB and IMXB Evolution: I. The Binary Radio Pulsar PSR J1614--2230}},
  year = {2011},
  journal = {\apj},
  volume = {732},
  pages = {70},
  doi = {10.1088/0004-637x/732/2/70},
  adsurl = {https://ui.adsabs.harvard.edu/abs/2011ApJ...732...70L}
}

@ARTICLE{Nauenberg1972,
  author = {{Nauenberg}, Michael},
  title = {{Analytic Approximations to the Mass-Radius Relation and Energy of Zero-Temperature Stars}},
  year = {1972},
  journal = {\apj},
  volume = {175},
  pages = {417},
  doi = {10.1086/151568},
  adsurl = {https://ui.adsabs.harvard.edu/abs/1972ApJ...175..417N}
}

@ARTICLE{vanSon2026,
  author = {{van Son}, Lieke A. C. and {Yamaguchi}, Natsuko and {Nagarajan}, Pranav and {Shenar}, Tomer and {Sen}, Koushik and {Laroche}, Alexander and {Leiner}, Emily M. and {Sana}, Hugues and {Pols}, Onno R.},
  title = {{Ongoing and Post-mass-transfer Binaries: A Living Catalog and Unified Review of Binary Mass-transfer Products}},
  year = {2026},
  journal = {\apjs},
  volume = {286},
  pages = {13},
  doi = {10.3847/1538-4365/ae8d04},
  archivePrefix = {arXiv},
  eprint = {2605.31290},
  primaryClass = {astro-ph.SR}
}

@ARTICLE{Tremblay2011,
  author = {{Tremblay}, P.-E. and {Bergeron}, P. and {Gianninas}, A.},
  title = {{An Improved Spectroscopic Analysis of DA White Dwarfs from the Sloan Digital Sky Survey Data Release 4}},
  journal = {\apj},
  year = {2011},
  volume = {730},
  pages = {128},
  doi = {10.1088/0004-637X/730/2/128},
  adsurl = {https://ui.adsabs.harvard.edu/abs/2011ApJ...730..128T}
}

@ARTICLE{Hale2021RACS,
  author = {{Hale}, C. L. and {McConnell}, D. and {Thomson}, A. J. M. and others},
  title = {{The Rapid ASKAP Continuum Survey Paper II: First Stokes I Source Catalogue Data Release}},
  journal = {Publications of the Astronomical Society of Australia},
  year = {2021},
  volume = {38},
  pages = {e058},
  doi = {10.1017/pasa.2021.47},
  archivePrefix = {arXiv},
  eprint = {2109.00956}
}

@ARTICLE{Duchesne2024RACS,
  author = {{Duchesne}, S. W. and {Grundy}, J. A. and {Heald}, G. H. and others},
  title = {{The Rapid ASKAP Continuum Survey V: Cataloguing the sky at 1367.5 MHz and the second data release of RACS-mid}},
  journal = {Publications of the Astronomical Society of Australia},
  year = {2024},
  volume = {41},
  pages = {e003},
  archivePrefix = {arXiv},
  eprint = {2311.12369}
}

@ARTICLE{Mauch2003SUMSS,
  author = {{Mauch}, T. and {Murphy}, T. and others},
  title = {{SUMSS: a wide-field radio imaging survey of the southern sky -- II. The source catalogue}},
  journal = {Monthly Notices of the Royal Astronomical Society},
  year = {2003},
  volume = {342},
  pages = {1117--1130},
  doi = {10.1046/j.1365-8711.2003.06605.x}
}

@ARTICLE{Manchester2005ATNF,
  author = {{Manchester}, R. N. and {Hobbs}, G. B. and {Teoh}, A. and {Hobbs}, M.},
  title = {{The Australia Telescope National Facility Pulsar Catalogue}},
  journal = {The Astronomical Journal},
  year = {2005},
  volume = {129},
  pages = {1993--2006},
  doi = {10.1086/428488},
  archivePrefix = {arXiv},
  eprint = {astro-ph/0412641}
}

@ARTICLE{Torres2007HR6046,
  author = {{Torres}, Guillermo},
  title = {{Hipparcos Astrometric Orbit and Evolutionary Status of HR 6046}},
  journal = {The Astronomical Journal},
  year = {2007},
  volume = {134},
  pages = {1916},
  doi = {10.1086/522624},
  eprint = {0708.2220},
  archivePrefix = {arXiv}
}

@ARTICLE{Yamaguchi2026PASP,
       author = {{Yamaguchi}, Natsuko and {El-Badry}, Kareem and {Reggiani}, Henrique and {Andrae}, Ren{\'e} and {Shahaf}, Sahar},
        title = "{Chemical Signatures of AGB Mass Transfer in Gaia White Dwarf Companions}",
      journal = {\pasp},
         year = 2026,
        month = feb,
       volume = {138},
       number = {2},
          eid = {024201},
        pages = {024201},
          doi = {10.1088/1538-3873/ae3d65},
archivePrefix = {arXiv},
       eprint = {2512.07972},
 primaryClass = {astro-ph.SR},
       adsurl = {https://scixplorer.org/abs/2026PASP..138b4201Y}
}

@ARTICLE{Hallakoun2026ApJ,
       author = {{Hallakoun}, Na'ama and {Shahaf}, Sahar and {Ben-Ami}, Sagi and {Ironi}, Oren and {Rekhi}, Param and {Rix}, Hans-Walter},
        title = "{IK Pegasi and the Double-merger Path to Type Ia Supernovae}",
      journal = {\apjl},
         year = 2026,
        month = feb,
       volume = {997},
       number = {2},
          eid = {L48},
        pages = {L48},
          doi = {10.3847/2041-8213/ae38ba},
archivePrefix = {arXiv},
       eprint = {2601.08903},
 primaryClass = {astro-ph.SR},
       adsurl = {https://scixplorer.org/abs/2026ApJ...997L..48H}
}

@ARTICLE{Shiraishi2026,
  author = {{Shiraishi}, Yuta and {Hotokezaka}, Kenta and {Masuda}, Kento and {Honda}, Satoshi and {Tanikawa}, Ataru and {Janssens}, Soetkin and {Tokuno}, Takato and {Shimasue}, Takumi and {Honjo}, Ryoga and {Sato}, Bun'ei and {Omiya}, Masashi and {Tajitsu}, Akito and {Izumiura}, Hideyuki},
  title = {Two unseen massive white dwarf candidates in close binaries},
  journal = {\pasj},
  year = {2026},
  volume = {78},
  pages = {382--404},
  doi = {10.1093/pasj/psaf148}
}

@ARTICLE{Hernandez2022,
  author = {{Hernandez}, M. S. and {Schreiber}, M. R. and {Parsons}, S. G. and {G{\"a}nsicke}, B. T. and {Toloza}, O. and {Zorotovic}, M. and {Raddi}, R. and {Rebassa-Mansergas}, A. and {Ren}, J. J.},
  title = {The white dwarf binary pathways survey -- VIII. A post-common envelope binary with a massive white dwarf and an active G-type secondary star},
  journal = {\mnras},
  year = {2022},
  volume = {517},
  pages = {2867--2875},
  doi = {10.1093/mnras/stac2837}
}

@ARTICLE{Yamaguchi2024Ultramassive,
  author = {{Yamaguchi}, Natsuko and {El-Badry}, Kareem and {Fuller}, Jim and {Latham}, David W. and {Cargile}, Phillip A. and {Mazeh}, Tsevi and {Shahaf}, Sahar and {Bieryla}, Allyson and {Buchhave}, Lars A. and {Hobson}, Melissa},
  title = {Wide post-common envelope binaries containing ultramassive white dwarfs: evidence for efficient envelope ejection in massive asymptotic giant branch stars},
  journal = {\mnras},
  year = {2024},
  volume = {527},
  pages = {11719--11739},
  doi = {10.1093/mnras/stad4005}
}

@ARTICLE{Dotter2016MIST,
  author = {{Dotter}, Aaron},
  title = {{MESA Isochrones and Stellar Tracks (MIST) 0: Methods for the Construction of Stellar Isochrones}},
  year = {2016},
  journal = {\apjs},
  volume = {222},
  pages = {8},
  doi = {10.3847/0067-0049/222/1/8},
  archivePrefix = {arXiv},
  eprint = {1601.05144}
}

@ARTICLE{Choi2016MIST,
  author = {{Choi}, Jieun and {Dotter}, Aaron and {Conroy}, Charlie and {Cantiello}, Matteo and {Paxton}, Bill and {Johnson}, Benjamin D.},
  title = {{MESA Isochrones and Stellar Tracks (MIST). I. Solar-scaled Models}},
  year = {2016},
  journal = {\apj},
  volume = {823},
  pages = {102},
  doi = {10.3847/0004-637X/823/2/102},
  archivePrefix = {arXiv},
  eprint = {1604.08592}
}

@ARTICLE{Masuda2022Isochrones,
  author = {{Masuda}, Kento},
  title = {{Detectability of Rotational Modulation in Kepler Sun-like Stars as a Function of Age}},
  journal = {\apj},
  year = {2022},
  volume = {937},
  pages = {94},
  doi = {10.3847/1538-4357/ac8d58},
  archivePrefix = {arXiv},
  eprint = {2209.03279}
}

@MISC{Masuda2023jaxstar,
  author = {{Masuda}, Kento},
  title = {{kemasuda/jaxstar: v0.1.0}},
  year = {2023},
  publisher = {Zenodo},
  doi = {10.5281/zenodo.8272017},
  url = {https://doi.org/10.5281/zenodo.8272017}
}

@ARTICLE{Buder2025GALAH,
  author = {{Buder}, Sven and {Kos}, Janez and {Wang}, Xi Ella and others},
  title = {{The GALAH survey: Data release 4}},
  journal = {\pasa},
  year = {2025},
  volume = {42},
  pages = {e051},
  doi = {10.1017/pasa.2025.26},
  archivePrefix = {arXiv},
  eprint = {2409.19858}
}

@ARTICLE{Salaris2022WD,
  author = {{Salaris}, Maurizio and {Cassisi}, Santi and {Pietrinferni}, Adriano and {Hidalgo}, Sebastian},
  title = {{The updated BaSTI stellar evolution models and isochrones -- III. White dwarfs}},
  journal = {\mnras},
  year = {2022},
  volume = {509},
  pages = {5197--5208},
  doi = {10.1093/mnras/stab3359},
  archivePrefix = {arXiv},
  eprint = {2111.09285}
}

@ARTICLE{Cassisi2007Conduction,
  author = {{Cassisi}, Santi and {Potekhin}, A. Y. and {Pietrinferni}, Adriano and {Catelan}, M. and {Salaris}, Maurizio},
  title = {{Updated Electron-Conduction Opacities: The Impact on Low-Mass Stellar Models}},
  journal = {\apj},
  year = {2007},
  volume = {661},
  pages = {1094--1104},
  doi = {10.1086/516819},
  archivePrefix = {arXiv},
  eprint = {astro-ph/0703011}
}

@ARTICLE{Wonnacott1994IKPeg,
  author = {{Wonnacott}, D. and {Kellett}, B. J. and {Smalley}, B. and {Lloyd}, C.},
  title = {{Pulsational activity on IK Pegasi}},
  journal = {\mnras},
  year = {1994},
  volume = {267},
  pages = {1045--1052},
  doi = {10.1093/mnras/267.4.1045}
}

@ARTICLE{Zorotovic2014,
       author = {{Zorotovic}, M. and {Schreiber}, M.~R. and {Parsons}, S.~G.},
        title = "{The evolution of the self-lensing binary KOI-3278: evidence of extra energy sources during CE evolution}",
      journal = {\aap},
         year = 2014,
        month = aug,
       volume = {568},
          eid = {L9},
        pages = {L9},
          doi = {10.1051/0004-6361/201424430},
archivePrefix = {arXiv},
       eprint = {1407.6615},
 primaryClass = {astro-ph.SR},
       adsurl = {https://scixplorer.org/abs/2014A&A...568L...9Z}
}

@ARTICLE{Karakas2014PASA,
       author = {{Karakas}, Amanda I. and {Lattanzio}, John C.},
        title = "{The Dawes Review 2: Nucleosynthesis and Stellar Yields of Low- and Intermediate-Mass Single Stars}",
      journal = {\pasa},
         year = 2014,
        month = jul,
       volume = {31},
          eid = {e030},
        pages = {e030},
          doi = {10.1017/pasa.2014.21},
archivePrefix = {arXiv},
       eprint = {1405.0062},
 primaryClass = {astro-ph.SR},
       adsurl = {https://scixplorer.org/abs/2014PASA...31...30K}
}

@ARTICLE{Karakas2016ApJ,
       author = {{Karakas}, Amanda I. and {Lugaro}, Maria},
        title = "{Stellar Yields from Metal-rich Asymptotic Giant Branch Models}",
      journal = {\apj},
         year = 2016,
        month = jul,
       volume = {825},
       number = {1},
          eid = {26},
        pages = {26},
          doi = {10.3847/0004-637X/825/1/26},
archivePrefix = {arXiv},
       eprint = {1604.02178},
 primaryClass = {astro-ph.SR},
       adsurl = {https://scixplorer.org/abs/2016ApJ...825...26K}
}

@ARTICLE{Rekhi2024ApJ,
       author = {{Rekhi}, Param and {Ben-Ami}, Sagi and {Hallakoun}, Na'ama and {Shahaf}, Sahar and {Toonen}, Silvia and {Rix}, Hans-Walter},
        title = "{Ba Enrichment in Gaia MS+WD Binaries: Tracing s-process Element Production}",
      journal = {\apjl},
         year = 2024,
        month = oct,
       volume = {973},
       number = {2},
          eid = {L56},
        pages = {L56},
          doi = {10.3847/2041-8213/ad77b9},
archivePrefix = {arXiv},
       eprint = {2407.07048},
 primaryClass = {astro-ph.SR},
       adsurl = {https://scixplorer.org/abs/2024ApJ...973L..56R}
}

@ARTICLE{Fink2010A&A,
       author = {{Fink}, M. and {R{\"o}pke}, F.~K. and {Hillebrandt}, W. and {Seitenzahl}, I.~R. and {Sim}, S.~A. and {Kromer}, M.},
        title = "{Double-detonation sub-Chandrasekhar supernovae: can minimum helium shell masses detonate the core?}",
      journal = {\aap},
         year = 2010,
        month = may,
       volume = {514},
          eid = {A53},
        pages = {A53},
          doi = {10.1051/0004-6361/200913892},
archivePrefix = {arXiv},
       eprint = {1002.2173},
 primaryClass = {astro-ph.SR},
       adsurl = {https://scixplorer.org/abs/2010A&A...514A..53F}
}

@ARTICLE{Marsh2004MNRAS,
       author = {{Marsh}, T.~R. and {Nelemans}, G. and {Steeghs}, D.},
        title = "{Mass transfer between double white dwarfs}",
      journal = {\mnras},
         year = 2004,
        month = may,
       volume = {350},
       number = {1},
        pages = {113-128},
          doi = {10.1111/j.1365-2966.2004.07564.x},
archivePrefix = {arXiv},
       eprint = {astro-ph/0312577},
 primaryClass = {astro-ph},
       adsurl = {https://scixplorer.org/abs/2004MNRAS.350..113M}
}

@ARTICLE{Guillochon2010,
       author = {{Guillochon}, James and {Dan}, Marius and {Ramirez-Ruiz}, Enrico and {Rosswog}, Stephan},
        title = "{Surface Detonations in Double Degenerate Binary Systems Triggered by Accretion Stream Instabilities}",
      journal = {\apjl},
         year = 2010,
        month = jan,
       volume = {709},
       number = {1},
        pages = {L64-L69},
          doi = {10.1088/2041-8205/709/1/L64},
archivePrefix = {arXiv},
       eprint = {0911.0416},
 primaryClass = {astro-ph.HE},
       adsurl = {https://scixplorer.org/abs/2010ApJ...709L..64G}
}

@ARTICLE{Pakmor2014,
       author = {{Pakmor}, R. and {Kromer}, M. and {Taubenberger}, S. and {Springel}, V.},
        title = "{Helium-ignited Violent Mergers as a Unified Model for Normal and Rapidly Declining Type Ia Supernovae}",
      journal = {\apjl},
         year = 2013,
        month = jun,
       volume = {770},
       number = {1},
          eid = {L8},
        pages = {L8},
          doi = {10.1088/2041-8205/770/1/L8},
archivePrefix = {arXiv},
       eprint = {1302.2913},
 primaryClass = {astro-ph.HE},
       adsurl = {https://scixplorer.org/abs/2013ApJ...770L...8P}
}

@ARTICLE{Tanikawa2018,
       author = {{Tanikawa}, Ataru and {Nomoto}, Ken'ichi and {Nakasato}, Naohito},
        title = "{Three-dimensional Simulation of Double Detonations in the Double-degenerate Model for Type Ia Supernovae and Interaction of Ejecta with a Surviving White Dwarf Companion}",
      journal = {\apj},
         year = 2018,
        month = dec,
       volume = {868},
       number = {2},
          eid = {90},
        pages = {90},
          doi = {10.3847/1538-4357/aae9ee},
archivePrefix = {arXiv},
       eprint = {1808.01545},
 primaryClass = {astro-ph.HE},
       adsurl = {https://scixplorer.org/abs/2018ApJ...868...90T}
}

@ARTICLE{Tanikawa2019,
       author = {{Tanikawa}, Ataru and {Nomoto}, Ken'ichi and {Nakasato}, Naohito and {Maeda}, Keiichi},
        title = "{Double-detonation Models for Type Ia Supernovae: Trigger of Detonation in Companion White Dwarfs and Signatures of Companions{\textquoteright} Stripped-off Materials}",
      journal = {\apj},
         year = 2019,
        month = nov,
       volume = {885},
       number = {2},
          eid = {103},
        pages = {103},
          doi = {10.3847/1538-4357/ab46b6},
archivePrefix = {arXiv},
       eprint = {1909.09770},
 primaryClass = {astro-ph.HE},
       adsurl = {https://scixplorer.org/abs/2019ApJ...885..103T}
}

@ARTICLE{Shen2018ApJ,
       author = {{Shen}, Ken J. and {Boubert}, Douglas and {G{\"a}nsicke}, Boris T. and {Jha}, Saurabh W. and {Andrews}, Jennifer E. and {Chomiuk}, Laura and {Foley}, Ryan J. and {Fraser}, Morgan and {Gromadzki}, Mariusz and {Guillochon}, James and et al.},
        title = "{Three Hypervelocity White Dwarfs in Gaia DR2: Evidence for Dynamically Driven Double-degenerate Double-detonation Type Ia Supernovae}",
      journal = {\apj},
         year = 2018,
        month = sep,
       volume = {865},
       number = {1},
          eid = {15},
        pages = {15},
          doi = {10.3847/1538-4357/aad55b},
archivePrefix = {arXiv},
       eprint = {1804.11163},
 primaryClass = {astro-ph.SR},
       adsurl = {https://scixplorer.org/abs/2018ApJ...865...15S}
}

@ARTICLE{El-Badry_2023OJAp....6E..28,
       author = {{El-Badry}, Kareem and {Shen}, Ken J. and {Chandra}, Vedant and {Bauer}, Evan B. and {Fuller}, Jim and {Strader}, Jay and {Chomiuk}, Laura and {Naidu}, Rohan P. and {Caiazzo}, Ilaria and {Rodriguez}, Antonio C. and et al.},
        title = "{The fastest stars in the Galaxy}",
      journal = {The Open Journal of Astrophysics},
         year = 2023,
        month = jul,
       volume = {6},
          eid = {28},
        pages = {28},
          doi = {10.21105/astro.2306.03914},
archivePrefix = {arXiv},
       eprint = {2306.03914},
 primaryClass = {astro-ph.SR},
       adsurl = {https://scixplorer.org/abs/2023OJAp....6E..28E}
}

@ARTICLE{GaiaMission2016,
       author = {{Gaia Collaboration} and {Prusti}, T. and {de Bruijne}, J.~H.~J. and others},
        title = {{The Gaia mission}},
      journal = {\aap},
         year = {2016},
       volume = {595},
        pages = {A1},
          doi = {10.1051/0004-6361/201629272}
}

@ARTICLE{GaiaDR4Release2026,
       author = {{Gaia Collaboration} and {Brown}, A.~G.~A. and {Vallenari}, A. and others},
        title = {{Gaia Data Release 4. Content and Properties}},
      journal = {arXiv e-prints},
         year = {2026},
archivePrefix = {arXiv},
       eprint = {2612.06191},
 primaryClass = {astro-ph.IM},
          url = {https://arxiv.org/abs/2612.06191}
}

@ARTICLE{Skrutskie2006TwoMASS,
       author = {{Skrutskie}, M.~F. and {Cutri}, R.~M. and {Stiening}, R. and others},
        title = {{The Two Micron All Sky Survey (2MASS)}},
      journal = {\aj},
         year = {2006},
       volume = {131},
        pages = {1163},
          doi = {10.1086/498708}
}

@ARTICLE{Wright2010WISE,
       author = {{Wright}, E.~L. and {Eisenhardt}, P.~R.~M. and {Mainzer}, A. and others},
        title = {{The Wide-field Infrared Survey Explorer (WISE): Mission Description and Initial On-orbit Performance}},
      journal = {\aj},
         year = {2010},
       volume = {140},
        pages = {1868},
          doi = {10.1088/0004-6256/140/6/1868}
}

@ARTICLE{Mainzer2011NEOWISE,
       author = {{Mainzer}, A. and {Bauer}, J. and {Grav}, T. and others},
        title = {{Preliminary Results from NEOWISE: An Enhancement to the Wide-field Infrared Survey Explorer for Solar System Science}},
      journal = {\apj},
         year = {2011},
       volume = {731},
        pages = {53},
          doi = {10.1088/0004-637X/731/1/53}
}
\bibliographystyle{aasjournalv7}
\end{document}